\documentclass[lettersize,journal]{IEEEtran}
\usepackage{amsmath,amsfonts}
\usepackage{optidef}

\usepackage{algpseudocode}
\usepackage{algorithm}
\usepackage{array}
\usepackage[caption=false,font=normalsize,labelfont=sf,textfont=sf]{subfig}
\usepackage{textcomp}
\usepackage{stfloats}
\usepackage{url}
\usepackage{verbatim}
\usepackage{graphicx}
\usepackage{cite}
\begin{document}

\title{Multi-Agent DDDQN Framework for Robust User Association under Backhaul and Mobility Constraints in mmWave IAB Networks}

\author{Banashree Sarma, IIT Madras
       
        % <-this % stops a space
}



\maketitle

\begin{abstract}

This letter proposes a distributed multi-agent reinforcement learning framework for backhaul-aware user association in mmWave integrated access and backhaul (IAB) networks. Each UE operates as an independent Dueling DDQN agent, while a centralized reward computed at the donor BS coordinates learning under coupled access, backhaul, and mobility constraints. This distributed–centralized hybrid design enables low-overhead local decision making while preserving global constraint satisfaction. To improve training efficiency, a two-stage curriculum is introduced to guide agents from static to mobile environments, and transfer learning is employed to scale the framework to larger UE densities with minimal retraining. Simulation results are presented to verify the performance gain of the proposed scheme over conventional user association techniques.

\end{abstract}


\section{Introduction}
\IEEEPARstart{I}{ntegrated} Access and Backhaul (IAB) networks have emerged as a key enabler for extending coverage and capacity in dense 5G and beyond deployments~\cite{IAB_survey,3gpp_38_874}. By allowing intermediate IAB nodes to relay both access and backhaul traffic through wireless links, these architectures significantly reduce fiber infrastructure costs while improving scalability and deployment flexibility. However, the reliance on multi-hop wireless backhaul creates strong coupling between access and backhaul performance, which complicates user association, load balancing, and mobility management. These interactions make the design of an adaptive and robust user association strategy particularly challenging in practical IAB networks.

Deep reinforcement learning (DRL) has recently emerged as a promising tool for user association~\cite{DRL_wireless_survey}. Although centralized DRL methods can achieve high throughput~\cite{zhang2020intelligent}, they require global channel information, introduce considerable backhaul signaling, and scale poorly with network size. Decentralized DRL approaches have been explored to mitigate these issues~\cite{lim2023distributed}; however, they often suffer from non-stationarity and unstable convergence due to simultaneous and uncoordinated policy updates~\cite{wong2023deep}.

Several DRL-based user association strategies have been proposed for heterogeneous and mmWave networks~\cite{Sana2020,Wang2021}. Sana \textit{et al.}~\cite{Sana2020} developed a multi-agent DRL framework for dynamic mmWave association, while Wang \textit{et al.}~\cite{Wang2021} studied energy-efficient association in ultra-dense deployments. However, most existing works overlook wireless backhaul constraints and do not incorporate explicit handover penalties, leading to degraded performance in mobile scenarios.

Multi-agent DRL further suffers from slow and unstable convergence as the number of interacting agents increases~\cite{MA_scaling}. The dueling DQN architecture~\cite{duelingDQN} offers improved learning stability through separate value and advantage estimation, while curriculum learning~\cite{curriculum_learning} enhances convergence by gradually increasing task complexity. Despite their individual benefits, these techniques have not been jointly explored for user association in mmWave IAB networks.

To address these challenges, we develop a \textit{curriculum-aware multi-agent dueling double deep Q-network (MA-DDDQN)} framework for adaptive user association in mmWave IAB networks. The proposed approach employs a progressive training curriculum that transitions from static to mobile user scenarios, enabling stable learning and smooth policy adaptation. A constraint-aware reward function enforces rate thresholds, incorporates backhaul limitations, and penalizes unnecessary handovers to enhance mobility robustness. Furthermore, transfer learning is used to scale trained policies from small to large network topologies, reducing retraining effort and improving scalability.

\textbf{The main contributions of this work are summarized as follows:}
\begin{itemize}
    \item We propose a hybrid decentralized MA-DDDQN framework for user association in mmWave IAB networks, where agents learn policies independently while a centralized DBS computes a global reward. This hybrid design provides coordination across agents with minimal signaling overhead.
    
    \item We develop a constraint-aware reward formulation that jointly accounts for rate thresholds, backhaul capacity constraints, and explicit handover penalties, enabling reliable user association under mobility and load variations.
    
    \item We integrate curriculum learning and transfer learning to progressively train agents from static to mobile environments and to efficiently scale the learned policies to larger network topologies. Simulation results show improved throughput, faster convergence, and significantly fewer handovers compared to baseline methods.
\end{itemize}

\section{SYSTEM MODEL AND PROBLEM FORMULATION}

\begin{figure}
    \centering
    \includegraphics[width=0.90\columnwidth,keepaspectratio]{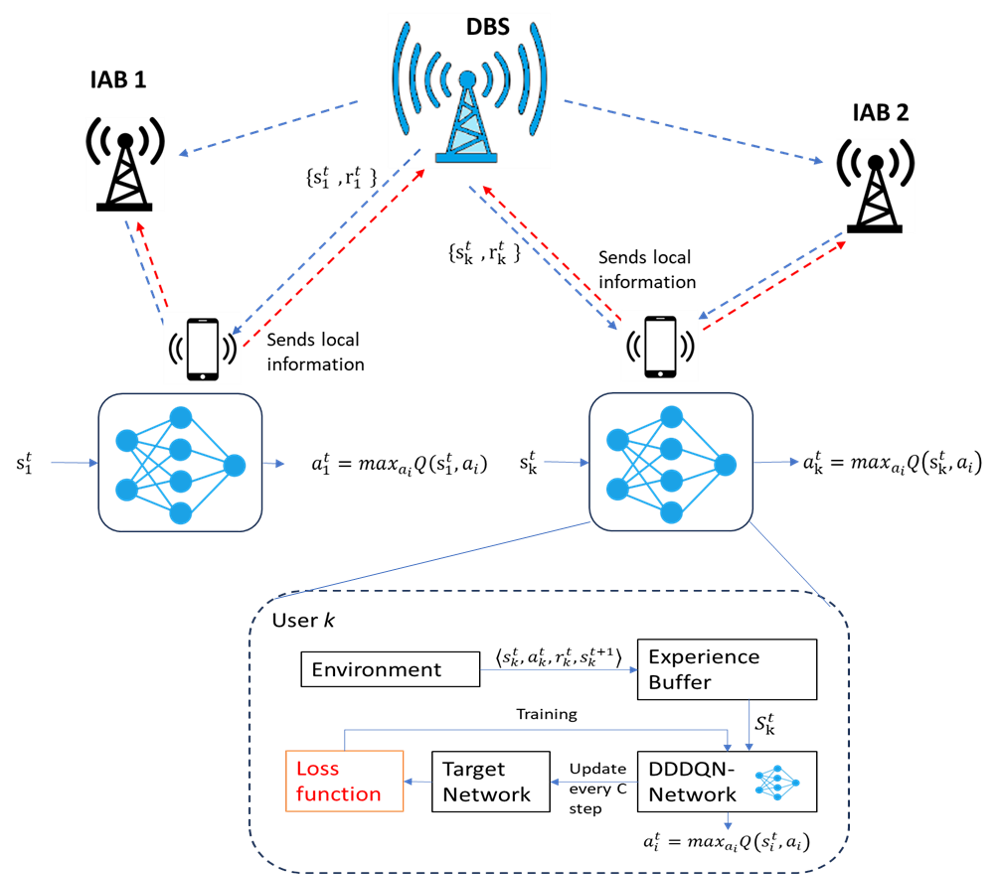}
    \caption{Architecture of the proposed MA-DDDQN framework; one UE agent is shown in detail.}
    \label{system}
\end{figure}
\subsection{System Model}

We consider a downlink mmWave Integrated Access and Backhaul (IAB) network comprising one fiber-connected Donor Base Station (DBS) and $L$ distributed IAB nodes, as illustrated in Fig.~\ref{system}. The DBS (indexed by $0$) provides high-capacity fiber connectivity and forwards traffic to the IAB nodes $\{1,\dots,L\}$ over wireless mmWave backhaul links. A total of $K$ UEs, indexed by $\mathcal{K}=\{1,\dots,K\}$, are randomly deployed in the coverage area. UEs are served exclusively by the IAB tier; direct DBS--UE access is excluded due to severe attenuation on non-LoS (NLoS) macro-to-UE links at 28~GHz.

\subsubsection{Path Loss Model}
Both access and backhaul links follow distance-dependent attenuation and directional antenna gains. The large-scale path loss between transmitter $i$ and receiver $j$ separated by $d_{i,j}$ is modeled as :
\begin{equation}
L_x(d_{i,j}) = 
10\log_{10}\!\left(\frac{4\pi d_0}{\lambda}\right)^2
+ 10 n_x \log_{10}\!\left(\frac{d_{i,j}}{d_0}\right)
+ X_x,
\label{eq:ci_model_final}
\end{equation}
where $x\in\{\mathrm{acc},\mathrm{bh}\}$ denotes access or backhaul,
$\lambda$ is the wavelength at $f_c$, $n_x$ is the path-loss exponent, and $X_x\sim\mathcal{N}(0,\sigma_x^2)$ is log-normal shadowing. Access links may be LoS or NLoS with different $(n_{\mathrm{acc}},\sigma_{\mathrm{acc}})$, whereas the shorter DBS--IAB backhaul links are assumed LoS and hence use a smaller exponent $n_{\mathrm{bh}}$.

\subsubsection{Directional Antenna Model}
Both UEs and IAB nodes employ directional arrays modeled by the standard sectored pattern~\cite{bai2014coverage}. The directivity gain at angle offset $\theta$ is $ G(\theta)=G^{\max}\mathbf{1}_{|\theta|\le \omega}+G^{\min}\mathbf{1}_{|\theta|>\omega}.$
where $(G^{\max},G^{\min})$ denote main-lobe and side-lobe gains, and $\omega$ is the half-beamwidth. For intended access links, perfect alignment is assumed, yielding $G^{\mathrm{tx}}_{l\to k}G^{\mathrm{rx}}_{k\to l}=G_s^{\max}G_r^{\max}$. For interfering links, transmit and receive angles are uniformly distributed over $[-\pi,\pi)$, and the combined gain takes one of
\[
\{G_s^{\max}G_r^{\max},\; G_s^{\max}G_r^{\min},\;
  G_s^{\min}G_r^{\max},\; G_s^{\min}G_r^{\min}\},
\]
with probabilities proportional to the angular widths of the corresponding main- and side-lobe sectors. This models random beam misalignment among unintended links.

\subsubsection{Access-Link SINR and Rate}
Each IAB node $l\ge 1$ serves its associated UE set $\mathcal{U}_l$ using orthogonal resources, giving UE $k\in\mathcal{U}_l$ an access bandwidth $B^{\mathrm{acc}}_{k,l}=B_{\mathrm{acc}}/|\mathcal{U}_l|$. The SINR at UE $k$ associated with node $l$ is
\[
\mathrm{SINR}^{\mathrm{acc}}_{k,l}
= \frac{
p_l \, G^{\mathrm{tx}}_{l\to k} G^{\mathrm{rx}}_{k\to l}\, L_{\mathrm{acc}}^{-1}(d_{l,k})
}{
N_0 B^{\mathrm{acc}}_{k,l}
+ \sum_{j\neq l} p_j\, G^{\mathrm{tx}}_{j\to k} G^{\mathrm{rx}}_{k\to j}\, L_{\mathrm{acc}}^{-1}(d_{j,k})
},
\]
and the access rate is $R^{\mathrm{acc}}_{k,l}
= B^{\mathrm{acc}}_{k,l}\log_2\!\bigl(1+\mathrm{SINR}^{\mathrm{acc}}_{k,l}\bigr).
$

\subsubsection{Backhaul Rate}
The total backhaul bandwidth $B_{\mathrm{bh}}$ is equally divided among the $L$ IAB nodes, giving node $l$ a bandwidth $B^{\mathrm{bh}}_l=B_{\mathrm{bh}}/L$. Since backhaul transmissions are orthogonal, no backhaul interference is present. The SINR on the DBS--IAB link is
\[
\mathrm{SINR}^{\mathrm{bh}}_{l}
= \frac{
p_{0}\, G^{\mathrm{tx}}_{0\to l} G^{\mathrm{rx}}_{l\to 0}\, L_{\mathrm{bh}}^{-1}(d_{0,l})
}{
N_0 B^{\mathrm{bh}}_{l}
},
\]
with corresponding rate $
R^{\mathrm{bh}}_{l}
= B^{\mathrm{bh}}_{l}\log_2\!\bigl(1+\mathrm{SINR}^{\mathrm{bh}}_{l}\bigr).
$

\subsubsection{End-to-End Throughput}
For a UE $k$ associated with IAB node $l$, the end-to-end rate is limited by both access capacity and the share of backhaul available to that node:$R_k = \min\!\left(
R^{\mathrm{acc}}_{k,l}, \;
\frac{R^{\mathrm{bh}}_l}{|\mathcal{U}_l|}
\right).
\label{eq:Rk_e2e_final}$
% \[
% R_k = \min\!\left(
% R^{\mathrm{acc}}_{k,l}, \;
% \frac{R^{\mathrm{bh}}_l}{|\mathcal{U}_l|}
% \right).
% \label{eq:Rk_e2e_final}
% \]

\subsection{Problem Formulation}

We consider proportional-fair (PF) user association based on the end-to-end UE rate defined in the system model. Let $\mathbf{U}=\{u_k^l\}$ denote the association matrix, where $u_k^l=1$ if UE $k$ is associated with IAB node $l\in\mathcal{L}\setminus\{0\}$ and $0$ otherwise. For UE $k$ associated with node $l$, the end-to-end rate $R_k$ is given by \eqref{eq:Rk_e2e_final} (i.e., the min of access and per-UE backhaul rates).
The PF-based association problem is
% \[
% \max_{\mathbf{U}}\;\sum_{k\in\mathcal{K}}\log\bigl(1+R_k(\mathbf{U})\bigr)
% \]
% subject to
% \[
% \sum_{k\in\mathcal{U}_l}R^{\mathrm{acc}}_{k,l}\le R^{\mathrm{bh}}_l,\quad \forall\, l\in\mathcal{L}\setminus\{0\} \qquad\text{(C1)}
% \]
% \[
% R_k \ge R_{\mathrm{th}},\quad \forall k\in\mathcal{K} \qquad\text{(C2)}
% \]
% \[
% u_k^l\in\{0,1\},\; \sum_{l\in\mathcal{L}\setminus\{0\}}u_k^l=1,\quad \forall k\in\mathcal{K}. \qquad\text{(C3)}
% \]
\begin{align}
\max_{\mathbf{U}} \quad & \sum_{k\in\mathcal{K}} \log\bigl(1+R_k(\mathbf{U})\bigr)  \nonumber \\
\text{s.t.}\quad 
& \sum_{k\in\mathcal{U}_l}R^{\mathrm{acc}}_{k,l}\le R^{\mathrm{bh}}_l, && \forall l\in\mathcal{L}\setminus\{0\} \tag{C1}\\[-4pt]
& R_k \ge R_{\mathrm{th}}, && \forall k\in\mathcal{K} \tag{C2}\\[-4pt]
& u_k^l\in\{0,1\},\; \sum_{l\in\mathcal{L}\setminus\{0\}}u_k^l=1, && \forall k\in\mathcal{K}. \tag{C3}
\end{align}

(C1) explicitly enforces backhaul feasibility at each IAB node, ensuring that the aggregate access throughput does not exceed the available backhaul capacity. (C2) guarantees minimum per-UE QoS, while (C3) ensures exclusive UE–IAB association. Due to the coupling imposed by (C1) and the combinatorial nature of (C3), the problem is non-convex and intractable for large networks.
We therefore adopt a multi-agent deep reinforcement learning (MADRL) approach in which each UE acts as an independent agent selecting its serving IAB node. A centralized evaluator at the DBS computes a global reward that mirrors the PF utility $\sum_k \log(1+R_k)$ while incorporating backhaul feasibility, QoS violation penalties, mobility-induced handovers, and user-drop penalties.

\section{Proposed Multi-Agent DDDQN Framework}

% We develop a scalable multi-agent deep reinforcement learning (MADRL) framework that directly learns the backhaul-aware association vector $u_{t,m}$, maximizing long-term proportional-fair (PF) utility in a fully decentralized setting while satisfying access and backhaul constraints. Each UE acts as an independent agent that observes its local environment and selects a serving IAB node using a dueling double DQN (D-DDQN), enabling the policy to account for mobility, link variation, and backhaul congestion.

% At every time step, an agent chooses an IAB according to its Q-values, and the selected IAB admits the UE only if access and backhaul resources are sufficient; otherwise, the UE is dropped. This implicit constraint handling avoids centralized coordination and allows agents to gradually learn load-aware, backhaul-feasible associations that reduce overload and unnecessary handovers.
In this section, we describe how backhaul-aware user association is learned using a distributed multi-agent DRL framework with centralized reward coordination. Each UE operates as an independent Dueling DDQN agent that selects its serving IAB based on local observations, while the donor BS computes a centralized reward enforcing access, backhaul, and mobility constraints. This hybrid design enables distributed execution with globally consistent behavior and no inter-agent communication. The learning unfolds over episodes and employs a two-stage curriculum that transitions from static to mobile environments for improved stability. Scalability is further enhanced through transfer learning, which initializes larger deployments from a smaller trained model.

\subsection{MADRL Components}

\textbf{Agents:} All $\mathcal{K}$ UEs act as independent agents.

\textbf{State:} Each UE observes local and common network information, including (i) distances to all IABs, (ii) its previously achieved rate, (iii) the previous-slot load $l_i^{t-1}$, and (iv) backhaul availability $bh_i^{t-1}$ for each IAB. These features provide implicit coordination without inter-agent signalling. The state of UE $k$ at time $t$ is expressed as
\[
s_k^t = \{d_{k1},\dots,d_{kS},\; R_k^{t-1},\; l_1^{t-1},\dots,l_S^{t-1},\; bh_1^{t-1},\dots,bh_S^{t-1}\}.
\]

\textbf{Action:} The action space consists of selecting one serving IAB: $\mathcal{A}_{\text{UE}} = \{1,\dots,S\} $. This decentralized formulation reduces the per-agent action space to $S$, in contrast to a centralized DRL scheme with $S^K$ joint actions, which becomes intractable even for moderate network sizes (e.g., $S^K \approx 10^7$ for $K{=}10$, $S{=}5$).

\textbf{Reward Function}
The reward is designed to maximize proportional fairness (PF) while enforcing backhaul feasibility, minimum-rate constraints, and mobility stability. The formulation combines (i) an admission-control mechanism that guarantees backhaul feasibility, (ii) a PF-based utility for admitted users, and (iii) penalties for QoS shortfall, handover events, and user drops.
\textbf{1) Admission control:} Let $a_k(t)$ be the IAB selected by UE $k$ at time $t$ with access rate $R_k(t)$. The aggregate demand at IAB $l$ is
$
S_l(t)=\sum_{k:a_k(t)=l} R_k(t),\qquad C_l(t):\text{backhaul capacity}.
$
If $S_l(t)>C_l(t)$, the admission controller rejects new requests and, if needed, drops low-rate incumbents. This produces the admission flag $m_k(t)\in\{0,1\}$ such that
\[
\sum_{k:a_k(t)=l} m_k(t)R_k(t)\le C_l(t),\ \forall l.
\]
\textbf{2) Effective rate and handover loss:}
For admitted users, the effective rate incorporates mobility-induced outages. If a handover occurs between $t{-}1$ and $t$, the UE experiences an interruption of $t_q$ within interval $\Delta t$:
\[
\hat{R}_k(t)= m_k(t) R_k(t)\Big(1-h_k(t)\tfrac{t_q}{\Delta t}\Big),
\]
where $h_k(t)\in\{0,1\}$ indicates a handover.

\textbf{3) Per-user reward:}
Each UE receives a shaped reward combining PF utility and penalties:
\begin{equation}
\begin{aligned}
r_k(t)=\;&\alpha \log\!\big(1+\hat{R}_k(t)\big)-\beta\,\big[R_{th}-\hat{R}_k(t)\big]_{+}  \\
&-c_{\mathrm{sw}}\, h_k(t)-c_{\mathrm{drop}}\, \big(1-m_k(t)\big),
\end{aligned}
\label{eq:reward}
\end{equation}
Here, $R_{\min}$ is the minimum rate requirement, and the coefficients $\alpha$, $\beta$, $c_{\mathrm{sw}}$, and $c_{\mathrm{drop}}$ control the trade-off among throughput, QoS, fairness, and mobility stability. 
 The total system reward is  $r(t)=\sum_{k=1}^{K} r_k(t)$, which enforces backhaul feasibility through admission control and provides dense feedback that promotes stable, fair, and high-throughput associations.

\subsection{Proposed MADRL based User Association}
\begin{algorithm}[t]
\caption{Curriculum-Aware MA-Dueling DDQN for User Association}
\label{alg:maddqn}
\begin{algorithmic}[1]
\State Initialize dueling Q-network $Q_k(s,a;\theta_k)$, target network $Q'_k$, and replay buffer $\mathcal{D}_k$ for each agent $k=1,\dots,K$.
\State Set curriculum: Phase~I (static UEs), Phase~II (mobile UEs with handover management)
\For{episode $e=1$ to $E$}
    \State Reset environment; DBS broadcasts initial states $\{s^1_j\}$
    \For{time step $t=1$ to $T$}
        
        \State Each agent selects action $a^t_k$ using $\epsilon$-greedy 
       \State DBS applies admission control, computes centralized PF-based reward $r(t)$, and broadcasts $\{s^{t+1}_k\}, r(t)$
       \State Each agent stores $(s^t_k,a^t_k,r(t),s^{t+1}_k)$ in $\mathcal{D}_k$
        \State Each agent samples a minibatch; compute DDQN target 
        $y = r + \gamma Q'_k(s',\arg\max_a Q_k(s',a;\theta_k))$
        \State Each agent updates $\theta_j$ by minimizing Huber loss between $y$ and $Q_k(s,a;\theta_k)$
        \State Every C steps $\theta'_k \leftarrow \theta_k$ 
     \EndFor
     \State Decay exploration rate $\epsilon$
\EndFor
\end{algorithmic}
\end{algorithm}

Algorithm~\ref{alg:maddqn} summarizes the proposed curriculum-aware multi-agent Dueling DDQN (MA-DDDQN) procedure. Each UE is modeled as an independent agent with a dueling Q-network, while the DBS provides common information and computes a centralized reward, enabling coordinated yet decentralized learning. 

\textbf{Initialization:}  
Each agent $k$ initializes its dueling Q-network $Q_k(s,a;\theta_k)$, target network $Q'_k$, and replay buffer $\mathcal{D}_k$ of size $B$. The DBS initializes global system parameters. Each agent follows its own $\epsilon$-greedy exploration schedule, and all target networks are synchronized every $C$ steps.

\textbf{Curriculum Phases:}  
Training proceeds in two stages.  
(i)~\textit{Phase~I:} UEs remain static, allowing agents to learn backhaul-feasible associations.  
(ii)~\textit{Phase~II:} UEs perform random-walk mobility; handover penalties are activated in the reward to discourage ping–pong switching.

\textbf{State and Action:}  
At each time step $t$, the DBS broadcasts the required network information, and each UE constructs its state $s_k^t$. The action $a_k^t$ (selected IAB) is chosen using an $\epsilon$-greedy policy, i.e., random with probability $\epsilon$ and $\arg\max_a Q_k(s_k^t,a;\theta_k)$ otherwise.

\textbf{Admission Control and Reward:}
The DBS evaluates the candidate associations $\{a_k^t\}$ and applies the admission-control mechanism discussed earlier in the reward formulation to ensure backhaul feasibility. The centralized reward $r(t)=\sum_{k} r_k(t)$ is then computed using~\eqref{eq:reward} and broadcast to all agents.

\textbf{Learning Update:}  
Each agent stores $(s_k^t,a_k^t,r(t),s_k^{t+1})$ in $\mathcal{D}_k$ and samples minibatches for gradient updates. The dueling decomposition is
\[
Q_k(s,a)=V_k(s)+\Big(A_k(s,a)-\tfrac{1}{|\mathcal{A}|}\sum_{a'}A_k(s,a')\Big),
\]
and the target $y=r+\gamma Q'_k\!\left(s',\,\arg\max_a Q_k(s',a;\theta_k)\right)$.
and the network parameters are updated by minimizing the Huber loss
$\mathcal{L}(\theta_k)=\mathbb{E}\big[\ell_{\text{Huber}}(y - Q_k(s_k^t,a_k^t;\theta_k))\big]$. The exploration parameter $\epsilon$ is annealed over time. With centralized reward but decentralized actions, agents gradually learn backhaul-feasible and mobility-stable association policies.

\subsection{Scalability via Transfer Learning}

To enable fast adaptation to larger user densities, we incorporate transfer learning (TL) into the training pipeline. Instead of training from scratch for every new configuration, we first train the agents in a moderate-sized environment (e.g., 6 UEs and 4 IABs) under the full curriculum schedule. Once convergence is achieved, we extract the learned parameters $\{\theta_j\}_{j=1}^{6}$ of the six homogeneous agents and compute an averaged initialization: $
\theta_{\mathrm{TL}} = \frac{1}{6}\sum_{j=1}^{6} \theta_j.
$. For a larger deployment (e.g., 9, 12, or 15 UEs), all agents are initialized with the same transferred parameters $\theta_{\mathrm{TL}}$, ensuring a consistent policy prior across the expanded agent set.

Since all agents share identical action semantics and similarly structured observations, the averaged policy offers an effective warm start that significantly reduces sample complexity and accelerates convergence. The transferred policy remains effective across varying UE densities and spatial layouts, provided the underlying traffic and mobility statistics do not undergo significant distributional shifts. TL thus acts as a lightweight and practical scalability mechanism, enabling rapid adaptation to larger or denser IAB networks without full retraining.

\section{NUMERICAL RESULTS}
\subsection{Simulation Setup}
We simulate a 28~GHz mmWave IAB network comprising one DBS and four IAB nodes with nominal coverage radii of 70~m and 40~m. Access and backhaul operate at 28~GHz with bandwidths of 100~MHz and 400~MHz. The key physical parameters are: $p_{\mathrm{DBS}}=40$~dBm, $p_l=30$~dBm, noise density $\gamma_{\mathrm{mm}}=-174$~dBm/Hz, antenna gains $G^{\max}_{l\to k}=10$~dB, $G^{\max}_{0\to l}=5$~dB, and $G^{\min}=0$~dB, QoS threshold $R_{\mathrm{th}}=50$~Mbps, access and backhaul path-loss exponents $n_{\mathrm{acc}}=2.1$ and $n_{\mathrm{bh}}=3.4$, and shadowing variances $\sigma_{\mathrm{acc}}=3.6$~dB and $\sigma_{\mathrm{bh}}=9.7$~dB.

Each agent employs a dueling DDQN with a two-layer shared feature encoder (64 units, ReLU), and separate value and advantage streams of dimensions $64\!\to\!32\!\to\!1$ and $64\!\to\!32\!\to\!|\mathcal{A}|$, respectively. Agents use a replay memory of $10^5$, learning rate $3\times10^{-4}$, batch size $8$, discount factor $\gamma=0.9$, and an $\epsilon$-greedy policy decaying from $0.9$ to $0.01$. Training consists of 50k episodes of 50 steps each, with target-network updates every 500 steps, and follows a two-phase curriculum: Phase~1 (13\,000 episodes) uses static UE locations to stabilize initial learning, after which UE mobility is introduced gradually via a random-walk model. During testing, all UEs move with full mobility and decisions are made based on instantaneous access and backhaul conditions.

\subsection{Simulation results}
\subsubsection{Impact of Curriculum Learning}
\begin{figure}[t]
    \centering
    \captionsetup[subfloat]{font= scriptsize}
    \subfloat[ \scriptsize Episodic reward\label{fig:reward_graph}]{
        \includegraphics[width=0.47\columnwidth]{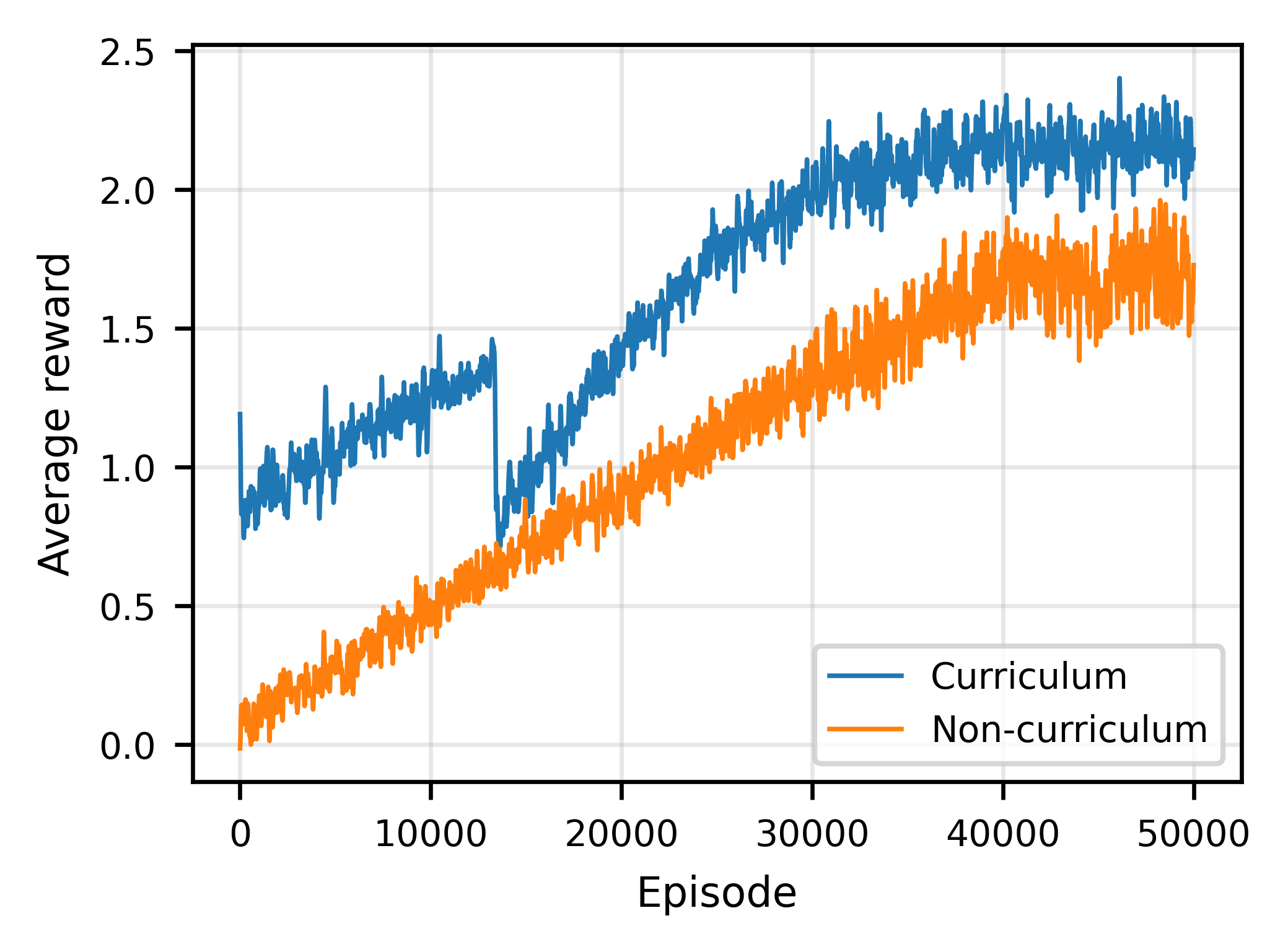}
    }\hfill
    \subfloat[\scriptsize Sum-rate\label{fig:rate_graph}]{
        \includegraphics[width=0.47\columnwidth]{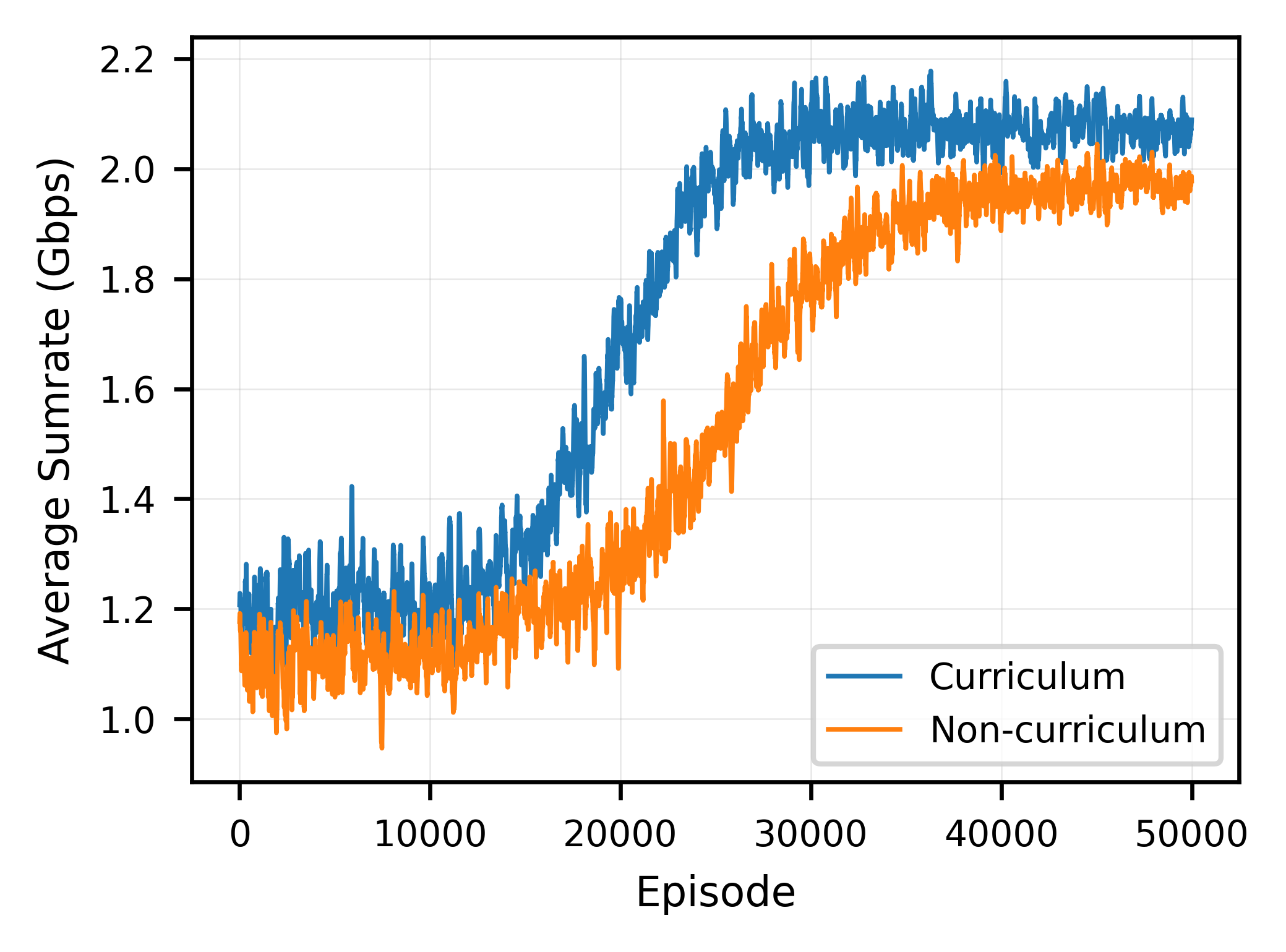}
    }
    \caption{Curriculum vs.\ non-curriculum: (a) episodic reward; (b) sum-rate.}
    \label{fig:fig1}
\end{figure}

Figure~\ref{fig:reward_graph} compares the episodic rewards under curriculum and non-curriculum training. The curriculum-based agent achieves a faster and more stable rise in reward and converges to a plateau that is roughly 20\% higher. A transient dip occurs at the Phase~1$\rightarrow$Phase~2 transition because mobility is introduced after initially training on static UEs, requiring the agent to readapt to time-varying access and backhaul conditions. In contrast, the non-curriculum agent is exposed to full mobility from the outset, resulting in slower and noisier convergence.

Figure~\ref{fig:rate_graph} shows the corresponding network sum-rate. Unlike the reward, the sum-rate evolves smoothly for both methods since it is unaffected by penalty terms related to backhaul overshoot, load imbalance, and handover events. Curriculum learning consistently yields higher steady-state throughput and faster convergence by exposing the agent to mobility in a gradual, structured manner.

\subsubsection{Backhaul Load Balancing and Handover Stabilization}
\begin{figure}[t]
    \centering
    \captionsetup[subfloat]{font= scriptsize}
    % 2a: Backhaul boxplots
    \subfloat[\scriptsize Backhaul load per IAB]{%
        \includegraphics[width=0.47\columnwidth]{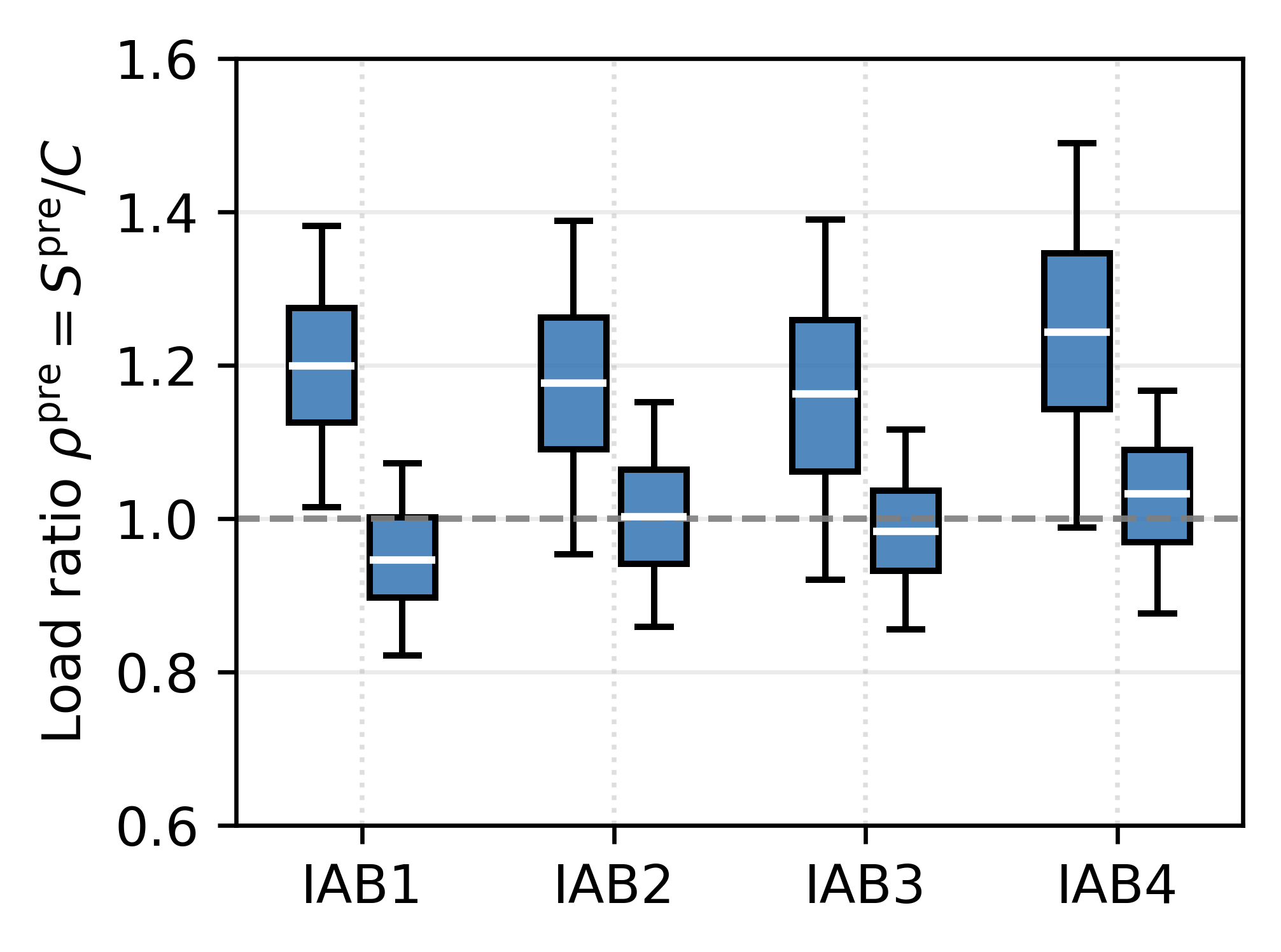}%
        \label{fig:backhaul_boxplot}
    }
    \hfill
    % 2b: Handover rate curve
    \subfloat[ \scriptsize Average handover rate vs. episode]{%
        \includegraphics[width=0.47\columnwidth]{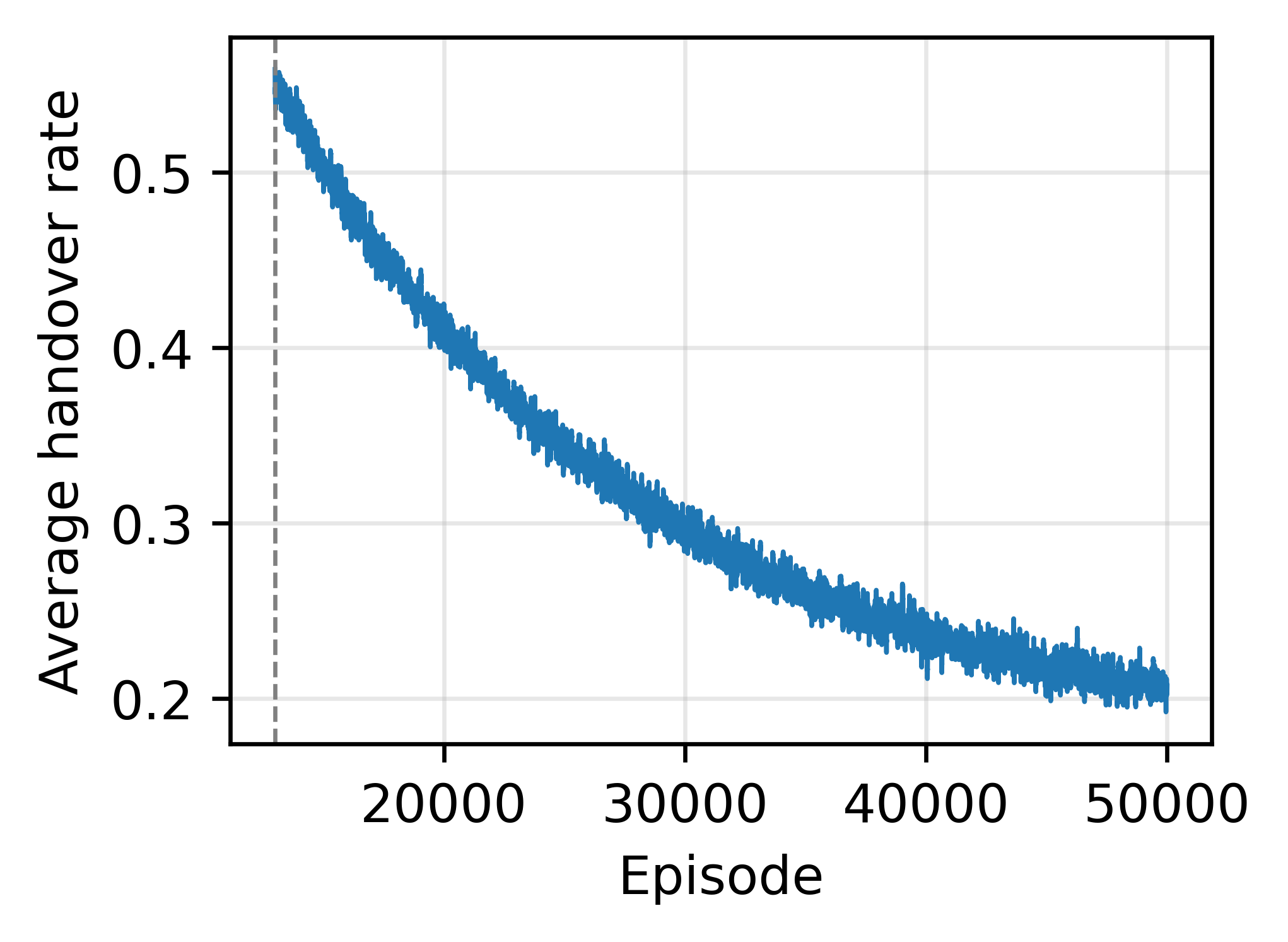}%
        \label{fig:handover_rate}
    }
    \caption{Backhaul load balancing and handover stabilization: 
    (a) normalized pre-decision backhaul load ratio $\rho^{\mathrm{pre}} = S^{\mathrm{pre}}/C$ 
    per IAB in early vs.\ late training; 
    (b) evolution of the average handover rate after enabling the handover penalty.}
    \label{fig:backhaul_handover}
\end{figure}
Figure~\ref{fig:backhaul_boxplot} shows the normalized backhaul load ratio $\rho^{\mathrm{pre}} = S^{\mathrm{pre}}/C$, defined as the ratio between 
the aggregate UE access rate forwarded by each IAB node and its 
available backhaul capacity. Values above one indicate overload. The 
boxplots summarize the first and last 10k training episodes, 
representing the early and late phases. Initially, all nodes operate in 
the overloaded regime due to purely SINR-driven associations. By the 
late phase, the DRL agent consistently drives the load ratio below one 
for all nodes, demonstrating effective backhaul-aware association and 
congestion mitigation.

Figure~\ref{fig:handover_rate} shows the evolution of the average handover rate after the handover penalty is activated at Episode~13\,000. The rate decreases smoothly throughout training, indicating that the agent learns to maintain more stable associations under mobility. These results show that the learned policy successfully enforces backhaul feasibility while suppressing unnecessary handovers.

\subsubsection{Scalability}
\begin{figure}[!t]
    \centering
    \captionsetup[subfloat]{font= scriptsize}
    % (a) reward vs episode
    \subfloat[\scriptsize Average reward versus episode for 9 and 20 UEs. ]{
        \includegraphics[width=0.47\columnwidth]{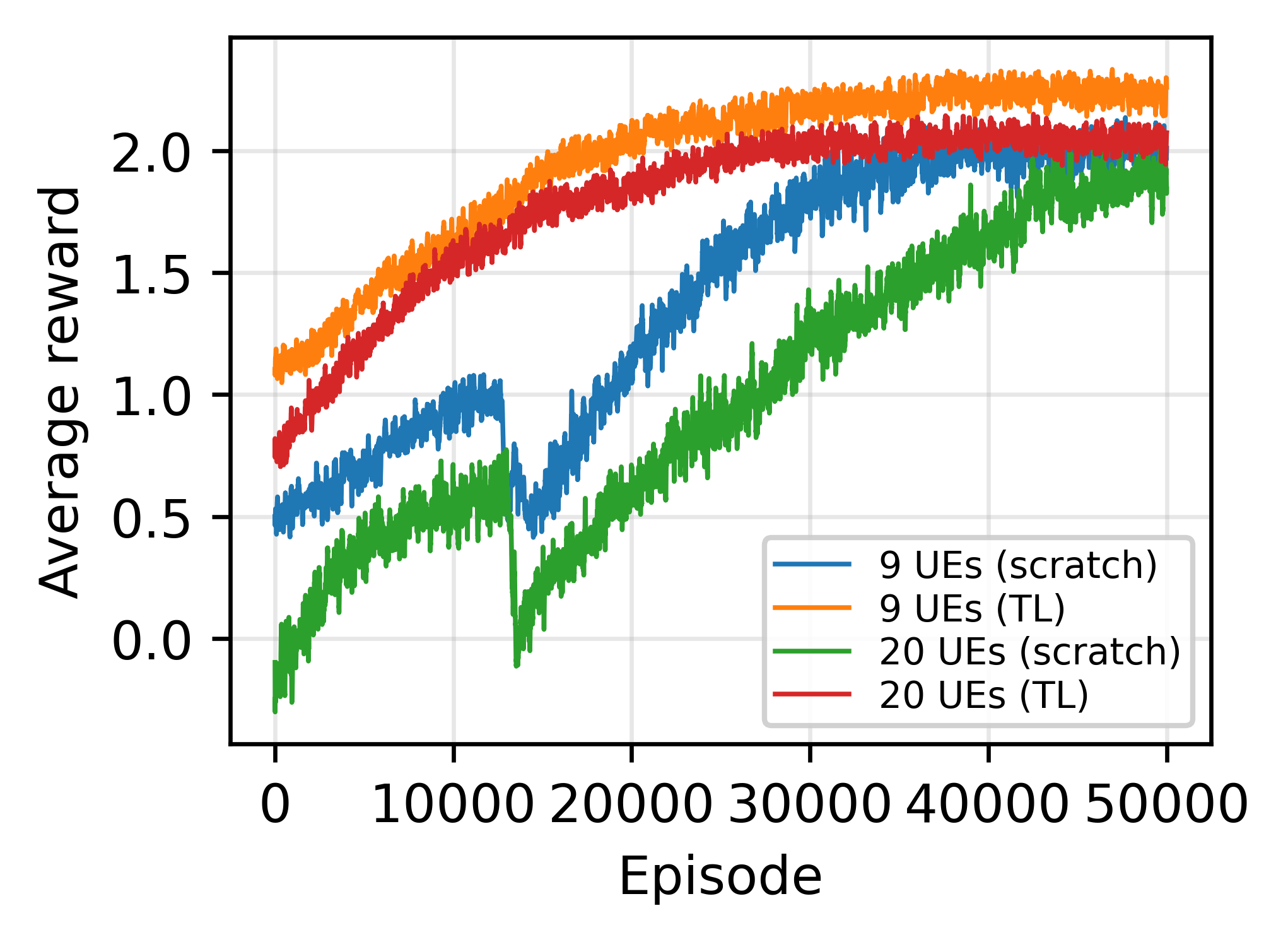}%
        \label{fig:tf_reward_curves}
    }\hfill
    % (b) episodes to convergence
    \subfloat[\scriptsize Episodes to convergence for 9, 15, and 20 UEs: scratch vs.\ TL]{
        \includegraphics[width=0.47\columnwidth]{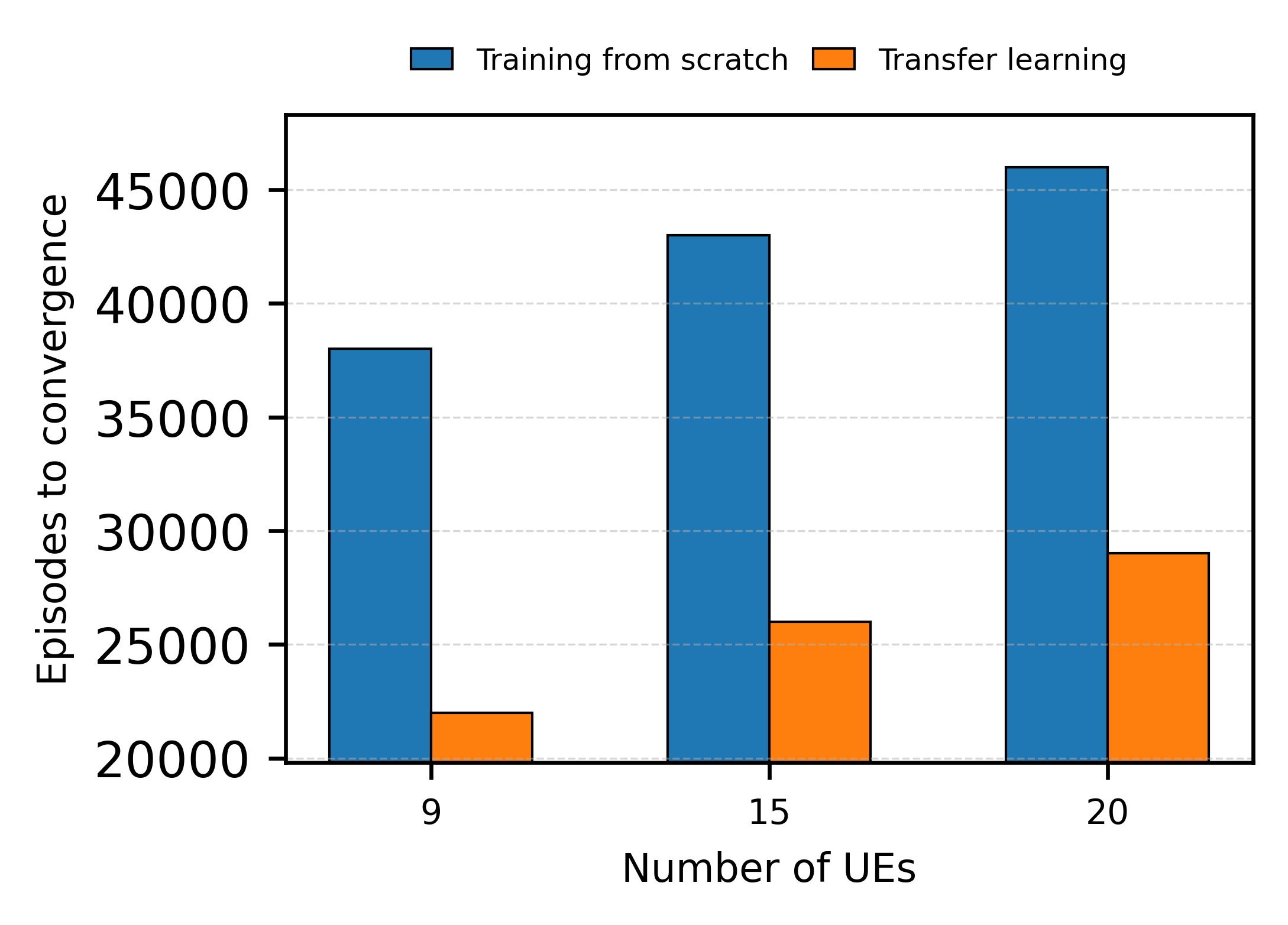}%
        \label{fig:tf_conv_bars}
    }
    \caption{Effect of transfer learning (TL) on scalability. }
    \label{fig:tf_scaling}
\end{figure}

Figure~\ref{fig:tf_reward_curves} compares the reward evolution for networks with 9 and 20 UEs under both scratch training and transfer learning (TL). As the number of UEs increases, the multi-agent problem becomes more challenging, leading to slower convergence when training from scratch. TL provides a significantly faster and more stable learning trajectory by initializing the agents with policies learned in a smaller network.

Figure~\ref{fig:tf_conv_bars} summarizes the convergence episodes for 9, 15, and 20 UEs. Scratch training requires progressively more episodes as the network size grows, while TL consistently reduces the convergence across all UE densities, thus demonstrating that TL effectively scales to larger UE populations by mitigating the increased learning complexity of multi-agent user association in IAB networks.

\subsubsection{Baseline Comparison}
\begin{figure}[t]
    \centering
    \includegraphics[width=0.65\columnwidth]{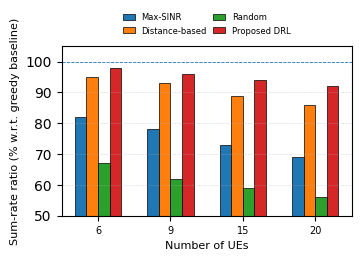}
    \caption{Sum-rate ratio (in \%) of Max--SINR, distance-based, random, and the proposed MADDQN method with respect to the centralized greedy upper bound for different numbers of UEs.}
    \label{fig:baseline_bars}
\end{figure}
We compare the proposed MADDQN policy with three practical heuristics: Max--SINR, distance-based, and random association. Max--SINR selects the strongest instantaneous link and applies the same hysteresis/TTT rule used in our method; the distance-based rule associates the closest BS; and random selection provides a naïve lower bound. All baselines use identical mobility, channel realizations, and admission rules.

For normalization, we use a centralized greedy, capacity-aware scheduler that admits UEs in descending rate until each BS's backhaul budget is saturated. While not globally optimal, this ``Greedy--Cap'' policy provides a tractable upper bound.

Figure~\ref{fig:baseline_bars} reports the downlink sum-rate, expressed as a percentage of the greedy upper bound, for 6--20 UEs. The proposed MADDDQN achieves \textbf{92--98\%} of the benchmark, the distance-based heuristic attains \textbf{86--95\%}, Max--SINR drops to \textbf{69--82\%} due to load imbalance, and random association yields \textbf{56--67\%}. These results show that MADDDQN learns to balance signal strength and backhaul usage more effectively than classical heuristics, sustaining high performance across varying UE densities.

\section{CONCLUSION}

We developed a multi-agent Dueling DDQN framework for backhaul-aware user association in mmWave IAB networks. Independent UE agents learn association policies while a centralized reward at the DBS enforces access, backhaul, and mobility constraints. Simulation results show that the proposed approach improves sum-rate, preserves backhaul feasibility, and reduces handovers compared with baseline heuristics. Curriculum learning accelerates convergence under mobility, and transfer learning enables fast adaptation to larger UE densities. Future work includes extending the framework to joint power and bandwidth allocation in multi-hop IAB systems.


\bibliographystyle{IEEEtran}
\bibliography{references}

\newpage

\vfill

\end{document}